\pdfoutput=1
\documentclass[10pt,twocolumn]{article}
\usepackage[T1]{fontenc}
\usepackage[utf8]{inputenc}
\usepackage{newtxtext,newtxmath}
\usepackage[margin=0.72in,columnsep=0.26in]{geometry}
\usepackage{booktabs,tabularx,array,multirow}
\usepackage{balance}
\usepackage[raggedright]{titlesec}
\usepackage{graphicx}
\usepackage{xcolor}
\usepackage{tikz}
\usetikzlibrary{positioning,arrows.meta,calc,decorations.pathreplacing}
\usepackage{pgfplots}
\pgfplotsset{compat=1.18}
\usepackage[numbers,sort&compress]{natbib}
\usepackage{caption}
\usepackage{enumitem}
\setlist{nosep,leftmargin=1.25em}
\usepackage{microtype}
\usepackage[hidelinks]{hyperref}
\usepackage{url}
\newcolumntype{L}{>{\raggedright\arraybackslash}X}
\definecolor{acc}{HTML}{7A1C1C}
\definecolor{acc2}{HTML}{1F4E79}
\definecolor{grey}{HTML}{666666}
\definecolor{tint}{HTML}{F5F5F5}

\title{\textbf{Encyclopedia Design for the Singularity:}\\[4pt]
\large Finite Print Codices, Epistemic Telemetry, and External Benchmark Architecture\\
for Machine-Speed Knowledge, Demonstrated on \emph{Index \& Plate} Volume~I}
\author{Fred Zimmerman\\
Index \& Plate, Nimble Books LLC, Ann Arbor, Michigan}
\date{11 December 2026}

\begin{document}
\twocolumn[
\begin{@twocolumnfalse}
\maketitle
\vspace{-0.8em}
\begin{abstract}
\noindent
Large language models realize a four-century ambition of universal knowledge compression, yet neural weights are opaque, unbounded, and subject to silent drift. As AI-driven knowledge velocity approaches machine speed, the reader's primary bottleneck shifts from retrieval to \emph{bounded finity}: epistemic legibility, finite scope, and falsifiable provenance. We argue that the print encyclopedia is not obsolete under accelerating change; its function inverts from archiving settled consensus to crystallizing fast-moving, contested domains into finite, dated, audit-verified physical codices. First, we trace the human urge to encyclopedize across four roots---cognitive external symbolic storage, a 5,200-year lineage from archaic Mesopotamian lexical tablets through Diderot's 1751 reference system, mythopoeic framing of naming as a finite ark against chaos, and post-Wikipedia publishing economics framing a proposed USD~29--49 practitioner desk-volume opportunity. Second, we audit eight external reference-design benchmarks (Oxford Companions, DK, Phaidon, Taschen, Tufte, Lupi, Felton, and Stiftung Buchkunst / Irma Boom) under monochrome print-on-demand (POD) constraints. Third, we specify a canonical six-primitive 8$\times$10-inch two-column LaTeX architecture (\texttt{encyclopedia\_8x10\_2col.tex} v2.0) and an emergent algorithmic imprint persona (\emph{Index \& Plate}: Renvoi~AI, Ledger~AI, Planche~AI) suited to contested records, datasets, and simulations. Fourth, we report a full production run on \emph{Encyclopedia of Algorithmic Warfare} (ISBN~9798259521575): 359 A--Z entries across all 26 letters, 237,718 words, 492 pages, 32 telemetry-scored dossiers, 12 commissioned 336.5-DPI \texttt{DeviceGray} plates, USD~37.99 retail list, 128/128 automated print checks passing, independent holistic review passing, and zero paid API spend, alongside eight build defects and five limitations.
\end{abstract}
\vspace{1.0em}
\noindent\rule{\textwidth}{0.4pt}
\vspace{0.6em}
\end{@twocolumnfalse}
]

\section{Introduction: Encyclopedias as Bounded Finity for the Singularity}
\label{sec:intro}

Discussions of technological acceleration---from Good's ultraintelligent machine \citep{good1965speculations} through Vinge's technological singularity \citep{vinge1993coming} and Kurzweil's exponential projections \citep{kurzweil2005singularity}---commonly assume that print reference media belong to an extinguished pre-digital regime. Wikipedia ended multi-volume general print encyclopedias in the 2000s; frontier large language models (LLMs) now appear to finish the job by answering arbitrary queries in seconds.

That conclusion misdiagnoses what an encyclopedia actually does for human cognition. Encyclopedias are instruments of \textbf{bounded finity}: they draw a deliberate, inspectable perimeter around a domain so a human mind can perceive its whole shape, proportions, and limits at once. Frontier LLMs already instantiate the mathematical dream pursued from Francis Bacon through \citet{otlet1934traite} and \citet{bush1945we}: compressing civilizational text into a single queryable representation. Yet statistical weights exhibit four structural pathologies precisely when knowledge velocity is highest:
\begin{enumerate}
\item \textbf{Opacity:} A reader cannot inspect the perimeter of what the model knows versus what it interpolates.
\item \textbf{Unboundedness:} Conversational streams offer no spatial horizon, no table of contents, and no sense of walking the full perimeter of a discipline (\emph{enkyklios paideia}).
\item \textbf{Silent drift:} Live web articles and model checkpoints change beneath citations without leaving an immutable, dated snapshot on a desk.
\item \textbf{Epistemic flattening:} Official claims, vendor marketing, investigative journalism, and independently verified measurements blend into fluent prose of uniform confidence.
\end{enumerate}

When information abundance approaches the Borgesian limit of infinite text \citep{borges1962babel}, scarcity flips: \textbf{bounded finity, explicit cutoff dates, multi-axis evidentiary transparency, and tactile navigability become high-value cognitive infrastructure.} Under accelerating change, the encyclopedia's function inverts. Rather than slowly archiving settled schoolbook consensus, a Singularity-era encyclopedia crystallizes a turbulent domain into a \emph{finite, dated, inspectable, falsifiable physical codex} bridged by URI to a living digital corpus.

This article recasts our external reference-design audit and imprint persona investigation into a formal engineering and design-theory report under the \emph{Story Operators New Media} (SONM) arXiv pipeline.

\paragraph{Contributions.}
(1)~A four-root analysis of the encyclopedic impulse (cognitive, cultural, mythopoeic, and commercial) establishing why finite codices retain irreplaceable utility beside LLMs (Section~\ref{sec:roots}).
(2)~An eight-benchmark external reference-design audit translated into monochrome print-on-demand (POD) physical constraints (Section~\ref{sec:benchmarks}).
(3)~A reusable, registry-bound six-primitive \LaTeX{} architecture (\path{templates/encyclopedia_8x10_2col.tex} v2.0) engineered for Singularity-era content types, paired with a trademark-screened algorithmic imprint persona (\emph{Index \& Plate}; Section~\ref{sec:architecture}).
(4)~A complete empirical production run on \emph{Encyclopedia of Algorithmic Warfare} (ISBN~9798259521575, 492 pages, 359 A--Z entries, 12 commissioned 336.5-DPI monochrome engraving plates), reporting measured typographic metrics, three build iterations, eight defects caught by automated and independent holistic gates, and residual limitations (Sections~\ref{sec:casestudy}--\ref{sec:limitations}).

\section{The Human Urge to Encyclopedize: Four Roots}
\label{sec:roots}

The impulse to name, classify, and bind a circle of knowledge did not begin with the eighteenth-century Enlightenment, nor will it evaporate under neural retrieval. It rests on four independent foundations that reinforce one another.

\subsection{Scientific and Cognitive Roots: Compression and the Extended Mind}

Human perception confronts an unbounded sensory stream. Cognitive psychology demonstrates that biological survival requires lossy categorization into prototypes and folk taxonomies \citep{rosch1975cognitive,berlin1992ethnobiological}, yet human naming immediately overshoots subsistence utility: every literate culture catalogs stars, flora, vessels, laws, and imaginary creatures because naming reduces uncertainty and enables relational reasoning.

\citet{donald1991origins} argued that humanity crossed into \emph{Theoretic Culture} only when biological working memory hit a hard ceiling and societies invented \textbf{External Symbolic Storage (ESS)}---clay tablets, lists, diagrams, and books. External records do not merely store finished thoughts; they restructure internal cognition by making large-scale comparison, contradiction detection, and systematic revision possible. Extending this view, \citet{clark1998extended} showed in the \emph{Extended Mind} thesis that well-structured external artifacts operate as active cognitive machinery. An alphabetized, cross-referenced codex functions as an addressable \emph{exocortex}: its spatial stability lets a reader hold competing definitions, historical lineages, and quantitative tables in peripheral view across a two-page spread.

Viewed through this lens, an LLM is a \emph{neural} external symbolic store---immensely broad, but spatially invisible. Compiling an audited print encyclopedia \emph{from} an algorithmic workflow executes the necessary inverse operation: projecting a high-dimensional latent manifold back onto a low-dimensional, human-inspectable, bounded physical medium.

\subsection{Cultural and Historical Lineage: 5,200 Years of Managing Overload}

As \citet{blair2010too} documented, ``information overload'' is not a twenty-first-century invention; encyclopedias repeatedly emerged whenever collective knowledge outgrew oral or single-library recall:

\begin{itemize}
\item \textbf{Mesopotamia (Archaic Lexical Lists and \emph{Urra = hubullu}, c.~3200--1800~BCE):} Almost simultaneously with the invention of cuneiform accounting, Sumerian scribes compiled archaic monolingual lexical lists classifying trees, wooden objects, animals, stones, stars, and professions; by the Old Babylonian period these evolved into the bilingual Sumerian--Akkadian \emph{Urra = hubullu} thematic series \citep{veldhius2014cuneiform}. Encyclopedizing was born in the same cradle as writing itself.
\item \textbf{Classical Antiquity (\emph{Enkyklios Paideia} and Pliny, 77~CE):} Greek \emph{enkyklios paideia} designated the complete circle of arts required of an educated citizen. Pliny the Elder's 37-book \emph{Naturalis Historia} \citep{pliny77naturalis} introduced the surviving table of contents and source-citing preface, explicitly attributing thousands of claims to prior authorities.
\item \textbf{Imperial China (\emph{Leishu}, 220--1782~CE):} From the \emph{Huanglan} through the 11,095-volume Ming \emph{Yongle Dadian} (1408) and Qing \emph{Siku Quanshu}, classified anthologies treated comprehensive cataloging as civilizational preservation and state legitimacy.
\item \textbf{Early Medieval West and Islamic Golden Age:} Isidore of Seville's seventh-century \emph{Etymologiae} \citep{isidore2006etymologies} fused naming with knowing as Roman infrastructure receded; in 987~CE Baghdad, the bookseller \citet{ibnalnadim1970fihrist} compiled the \emph{Kit\=ab al-Fihrist}, an exhaustive bio-bibliographic map of ``the books of all nations.'' High medieval \emph{specula} such as Vincent of Beauvais's \emph{Speculum Maius} (c.~1255) conceived the book as a mirror reflecting creation whole.
\item \textbf{The Enlightenment (\emph{Encyclop\'edie}, 1751--1772):} \citet{diderot1751encyclopedie} introduced two design inventions central to our architecture: (i)~elevating practical craft and engineering to full copperplate dignity (\emph{Planches}), and (ii)~weaponizing the \emph{renvoi} (cross-reference) to juxtapose official doctrine against cold empirical articles so readers detect contradictions themselves.
\item \textbf{Nineteenth-Century Browsability (Brockhaus, 1796):} Friedrich Arnold Brockhaus's \emph{Konversationslexikon} broke the treatise-monograph mold by pioneering short-to-medium alphabetical entries written for curious non-specialists---the direct ancestor of modern desk companions.
\end{itemize}

\begin{figure*}[t]
\centering
\begin{tikzpicture}[
  era/.style={draw=black!65, fill=#1, rounded corners=2pt, minimum width=2.05cm, minimum height=1.08cm, align=center, font=\scriptsize},
  arr/.style={-{Latex[length=2mm]}, thick, black!70}
]
\node[era=black!4]  (e1) at (0.0,0) {\textbf{3200\,BCE}\\Archaic Lexical\\{\tiny Lists $\to$ Urra}};
\node[era=black!6]  (e2) at (2.4,0) {\textbf{77--1255\,CE}\\Pliny, Fihrist,\\{\tiny Leishu, Specula}};
\node[era=black!9]  (e3) at (4.8,0) {\textbf{1751--1796}\\Diderot Planches\\{\tiny \& Brockhaus}};
\node[era=black!12] (e4) at (7.2,0) {\textbf{1934--2001}\\Mundaneum,\\{\tiny Memex, Wiki}};
\node[era=black!16] (e5) at (9.6,0) {\textbf{2020s}\\Frontier LLMs\\{\tiny Latent weights}};
\node[era=acc!14, draw=acc, line width=0.9pt] (e6) at (12.2,0) {\textbf{\color{acc}Singularity Era}\\Finite Codex +\\{\tiny Living Graph}};

\draw[arr] (e1) -- (e2);
\draw[arr] (e2) -- (e3);
\draw[arr] (e3) -- (e4);
\draw[arr] (e4) -- (e5);
\draw[arr, acc, line width=1pt] (e5) -- (e6);

\draw[decorate, decoration={brace, amplitude=4pt}, black!65] (0.0,0.72) -- (9.6,0.72)
  node[midway, above=5pt, font=\scriptsize\itshape] {Compression arc: externalizing \& compressing unbounded human knowledge};
\node[above=4pt, font=\scriptsize\bfseries, text=acc, align=center] at (12.2,0.62) {The Inversion:\\Crystallizing weights};
\node[below=5pt, font=\scriptsize, text=grey, align=center, text width=13.2cm] at (6.1,-0.62)
  {Each transition responded to an information-overload crisis. Under LLMs, compression is solved; the new scarcity is boundedness, explicit evidentiary cutoffs, visual telemetry, and falsifiable provenance.};
\end{tikzpicture}
\caption{The 5,200-year arc of External Symbolic Storage and the Singularity inversion. Rather than competing with LLMs on unbounded retrieval, a modern print encyclopedia projects a fast-moving domain into a finite, dated, inspectable artifact bridged to a living digital corpus.}
\label{fig:arc}
\end{figure*}
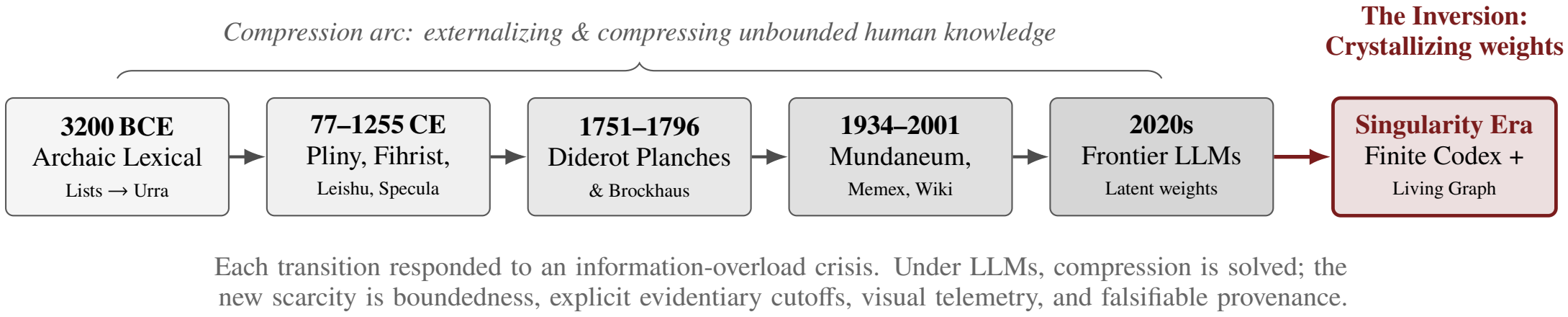

\subsection{Mythopoeic Roots: Naming, Entropy, and the Civilizational Ark}

Beneath administrative utility lies a mythopoeic layer explaining why holding a bounded encyclopedia feels qualitatively distinct from scrolling a search feed. In \emph{Genesis}~2:19--20, naming the living creatures is the first creative act delegated to humanity---establishing dominion and accountable relationship out of undifferentiated chaos. Egyptian \emph{Thoth} (keeper of sacred words, balance-scales, and \emph{Ma'at}) and Babylonian \emph{Nabu} (holder of the \emph{Tablet of Destinies}) cast cataloging as a ritual holding back cosmic entropy.

In times of civilizational upheaval, this impulse recurs as the \textbf{knowledge ark}: from Ashurbanipal's Nineveh library and Isidore's post-Roman synthesis to Wells's \emph{World Brain} \citep{wells1938world} and Asimov's \emph{Encyclopedia Galactica} \citep{asimov1951foundation} compiled on Terminus to shorten a coming dark age. Yet \citet{borges1962babel} exposed the paradox at the heart of total archives: an infinite library containing every permutation of letters is indistinguishable from noise. As \citet{eco2009infinity} summarized in \emph{The Infinity of Lists}, ``culture wants to make infinity comprehensible.'' Meaning requires curation, visible boundaries, and an editorial point of view.

\subsection{Post-Wikipedia Publishing Economics and the Proposed Middle Tier}

Wikipedia and live AI assistants eroded the retail market for general multi-volume print sets. University presses (Oxford University Press, Cambridge University Press, MIT Press) concentrated upward into \$150--\$300 institutional B2B handbooks and library-licensed platforms (\emph{Oxford Reference}, \emph{Oxford Research Encyclopedias}, \emph{Cambridge Core}). While we do not present a formal cross-publisher pricing survey here, that structural bifurcation suggests a proposed commercial opportunity between:
\begin{itemize}
\item \textbf{Free, infinite, voiceless feeds:} Wikipedia and chatbot sessions---unbounded, committee-averaged or ephemeral, lacking physical permanence and multi-variable visual craft; and
\item \textbf{\$150--\$300 institutional handbooks:} Authoritative, but priced out of individual practitioners' desks and visually austere.
\end{itemize}
Single-volume 8$\times$10-inch print-on-demand reference encyclopedias priced at \$29--\$49 target this proposed middle tier: finite, voice-driven, locally audited physical-format artifacts designed for analysts, engineers, wargamers, and researchers to keep beside a keyboard.

\section{External Design Benchmarks and POD Engineering Constraints}
\label{sec:benchmarks}

To ensure our canonical format meets contemporary editorial-design standards rather than merely compiling Markdown into two columns, we benchmarked eight influential reference publishers and information designers---contextualized by international book-design competitions (\emph{Stiftung Buchkunst}, AIGA \emph{50 Books | 50 Covers}, and Type Directors Club) and canonical typographic treatises \citep{bringhurst2012elements,hochuli2008detail,mullerbrockmann1981grid}. Table~\ref{tab:benchmarks} summarizes what transfers cleanly to monochrome 50-lb uncoated POD stock (Lightning Source / Ingram) and what fails physically.

\begin{table*}[t]
\centering
\caption{External benchmark audit across eight reference-design archetypes, evaluated against monochrome 50-lb uncoated print-on-demand (POD) manufacturing constraints.}
\label{tab:benchmarks}
\footnotesize
\renewcommand{\arraystretch}{1.18}
\begin{tabularx}{\textwidth}{@{} >{\raggedright\arraybackslash\bfseries}p{2.75cm} L L L @{}}
\toprule
Benchmark & Signature Design Mechanics & Transfers to 8$\times$10 B\&W POD & Fails on 50-lb Uncoated POD \\
\midrule
Oxford Companions & 2-col (45--55 chars/line), 16--18\,pt headword headroom, outer dictionary guide words, small-caps \emph{renvois} & Core reading measure, asymmetric header leading, outer guide words, browsing rhythm & Purely verbal pages lack visual telemetry for quantitative or contested domains \\
\addlinespace[3pt]
DK (\emph{Big Ideas}) & Modular 3--4 col dashboard zones; timelines, callouts, flowcharts, multiple entry ramps & Multi-entry visual pacing (scanners read data strips before deep prose) & Relies on 4-color zone coding; over-busy spreads clutter monochrome stock \\
\addlinespace[3pt]
Phaidon Catalogs & Strict symmetrical catalog grid, uniform entry calm, generous whitespace, crisp sans labels & Consistent visual grammar across 350+ entries; sans-serif metadata contrast & High-whitespace luxury inflates POD page count and retail price \\
\addlinespace[3pt]
Taschen Visual & Fluid multi-scale exhibition pacing alternating quiet prose with dramatic plate spreads & Scale contrast between 2-col prose and full-width 330-DPI engraving plates & Full-bleed solid black pages cause show-through (ghosting) on 50-lb white stock \\
\addlinespace[3pt]
Edward Tufte \citep{tufte1983visual,tufte1990envisioning,tufte2006beautiful} & High data-ink ratio, zero chartjunk, inline word-sized sparklines, small multiples & Vector TikZ sparklines and hairline grids render at infinite DPI in pure black & Requires tight editorial restraint to keep tables and graphics synchronized \\
\addlinespace[3pt]
Giorgia Lupi \citep{lupi2016dear} & \emph{Data Humanism}: expressive multi-variable glyphs encoding qualitative nuance and uncertainty & Structured multi-axis glyph strips encoding provenance, corroboration, and dispute & Hand-drawn idiosyncrasy must be distilled into deterministic vector macros \\
\addlinespace[3pt]
Nicholas Felton & Swiss-precision KPI strips, monospace/technical companion typography, strict tabular figures & Separating narrative prose (serif) from telemetry/metrics (sans + tabular mono) & Sterile unless balanced by warm serif narrative and sharp editorial voice \\
\addlinespace[3pt]
Irma Boom / Stiftung Buchkunst & Book as tactile architectural object: fore-edge indexing, bold structural dividers & Pure-ink stepped A--Z outer-margin thumb tabs inside $\geq$0.525\,in safe zone & Physical die-cuts, specialty stocks, and edge-paint are unavailable in POD \\
\bottomrule
\end{tabularx}
\end{table*}

\subsection{Why New Singularity-Era Content Types Demand New Primitives}

Classical encyclopedias assumed slow-moving, settled, purely verbal subjects. Singularity-era reference publishing must accommodate five qualitatively new content classes:
\begin{enumerate}
\item \textbf{Contested high-velocity domains} (military AI, biosecurity, frontier governance) where official statements, investigative leaks, and forensic fieldwork disagree sharply.
\item \textbf{Quantitative datasets and corpus explorers} (bibliometric graphs, RKHS semantic spaces, economic series) needing compact KPI summaries and distribution trends.
\item \textbf{Simulation-informed books and wargames} where findings consist of outcome frequencies across hundreds or thousands of heuristic runs rather than single historical anecdotes.
\item \textbf{Polyphonic oral histories and bilingual archives} requiring side-by-side witness or facing-text juxtaposition without editorial erasure.
\item \textbf{Living digital-print hybrids} where an immutable dated print edition must link cleanly to an evolving online discovery surface (\texttt{llms.txt}, dataset endpoints, errata).
\end{enumerate}

Empirical measurement of our initial 8$\times$10 prototype (v1, 478 pages) confirmed that its two-column Pagella measure averaged \textbf{50.6 characters per line} (IQR 48--53 across 2,436 sampled lines)---dead center of Bringhurst's 45--55 multi-column target \citep{bringhurst2012elements}---yet exposed six concrete gaps against Table~\ref{tab:benchmarks}: single-family typography (no sans-serif/tabular companion), no physical fore-edge A--Z thumb navigation, fixed policy-only telemetry axes, no native KPI/sparkline block, no side-by-side dialectical box, and no entry taxonomy ribbon or living-graph colophon.

\section{Canonical Six-Primitive Architecture and Imprint Persona}
\label{sec:architecture}

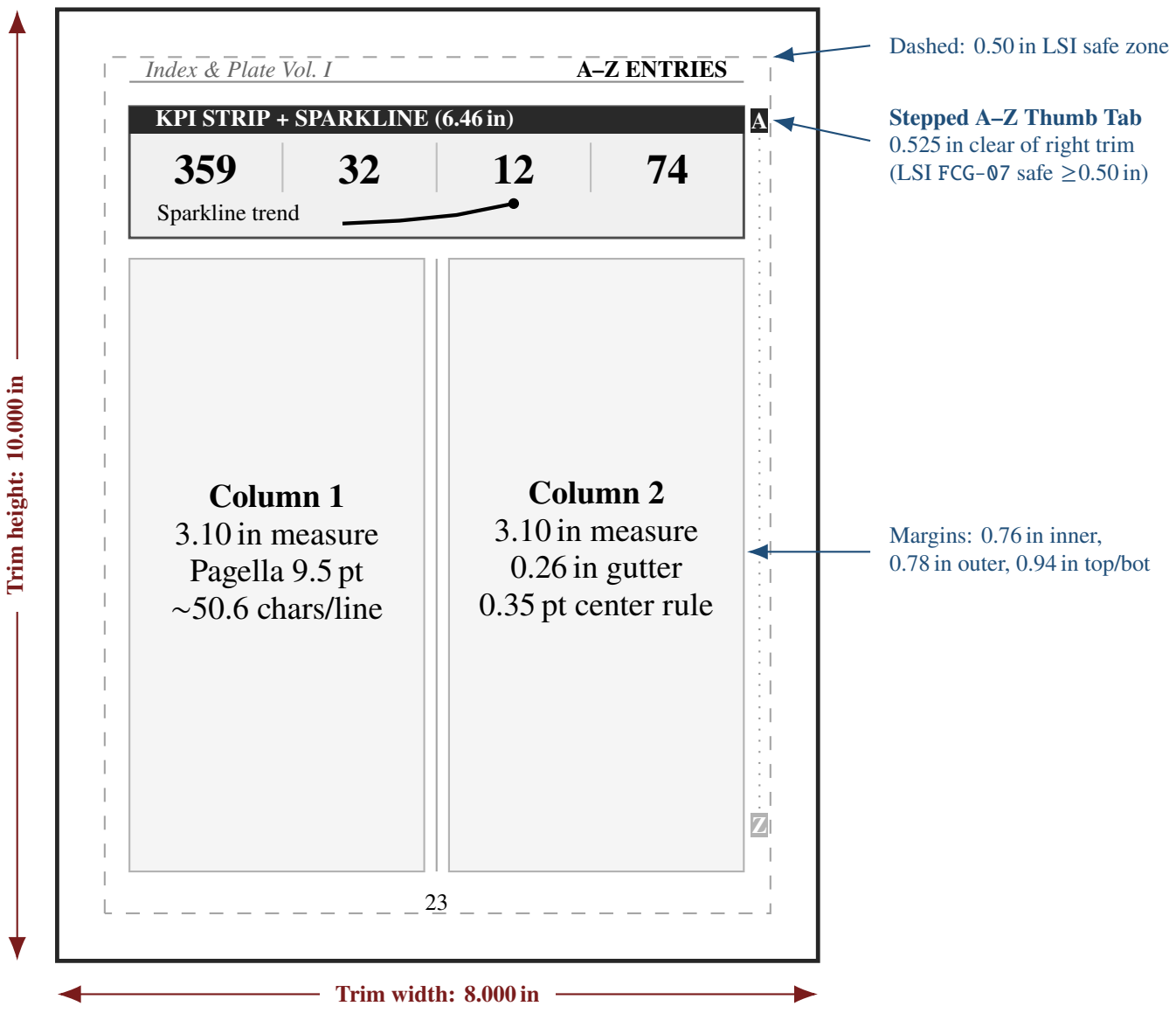
\begin{figure*}[t]
\centering
\begin{tikzpicture}[scale=0.72, every node/.style={font=\scriptsize}]
  \draw[line width=0.9pt, black!85, fill=white] (0,0) rectangle (8,10);
  \draw[dashed, black!35, line width=0.4pt] (0.5,0.5) rectangle (7.5,9.5);
  \draw[black!45, line width=0.4pt] (0.76,9.24) -- (7.22,9.24);
  \node[anchor=west, font=\tiny\itshape, text=grey] at (0.76,9.37) {Index \& Plate Vol.~I};
  \node[anchor=east, font=\tiny\bfseries] at (7.22,9.37) {A--Z ENTRIES};
  \draw[fill=black!6, draw=black!70, line width=0.55pt] (0.76,7.60) rectangle (7.22,8.98);
  \fill[black!84] (0.76,8.70) rectangle (7.22,8.98);
  \node[anchor=west, text=white, font=\tiny\bfseries] at (0.86,8.84) {KPI STRIP + SPARKLINE (6.46\,in)};
  \foreach \x/\v in {1.56/359, 3.18/32, 4.80/12, 6.42/74} {
    \node[font=\small\bfseries] at (\x,8.32) {\v};
  }
  \draw[black!25] (2.37,8.08) -- (2.37,8.60) (3.99,8.08) -- (3.99,8.60) (5.61,8.08) -- (5.61,8.60);
  \draw[black, line width=0.8pt] (3.0,7.75) -- (3.6,7.78) -- (4.2,7.84) -- (4.8,7.96);
  \fill[black] (4.8,7.96) circle (1.6pt);
  \node[anchor=west, font=\tiny] at (0.88,7.84) {Sparkline trend};
  \draw[fill=tint, draw=black!30] (0.76,0.94) rectangle (3.86,7.38);
  \draw[fill=tint, draw=black!30] (4.12,0.94) rectangle (7.22,7.38);
  \draw[black!35, line width=0.4pt] (3.99,0.94) -- (3.99,7.38);
  \node[align=center, font=\scriptsize] at (2.31,4.3) {\textbf{Column 1}\\3.10\,in measure\\Pagella 9.5\,pt\\$\sim$50.6 chars/line};
  \node[align=center, font=\scriptsize] at (5.67,4.3) {\textbf{Column 2}\\3.10\,in measure\\0.26\,in gutter\\0.35\,pt center rule};
  \fill[black!86] (7.295,8.71) rectangle (7.475,8.96);
  \node[text=white, font=\tiny\bfseries] at (7.385,8.835) {A};
  \draw[black!40, dotted] (7.385,8.65) -- (7.385,1.55);
  \fill[black!30] (7.295,1.30) rectangle (7.475,1.55);
  \node[text=white, font=\tiny\bfseries] at (7.385,1.425) {Z};
  \node[font=\tiny] at (3.99,0.62) {23};
  \draw[{Latex[length=1.8mm]}-{Latex[length=1.8mm]}, acc] (0, -0.35) -- (8, -0.35) node[midway, fill=white, font=\tiny\bfseries] {Trim width: 8.000\,in};
  \draw[{Latex[length=1.8mm]}-{Latex[length=1.8mm]}, acc] (-0.42, 0) -- (-0.42, 10) node[midway, sloped, fill=white, font=\tiny\bfseries] {Trim height: 10.000\,in};
  \draw[-{Latex[length=1.6mm]}, acc2] (8.55,9.62) -- (7.52,9.50);
  \node[anchor=west, align=left, font=\tiny, text=acc2] at (8.58,9.62) {Dashed: 0.50\,in LSI safe zone};
  \draw[-{Latex[length=1.6mm]}, acc2] (8.55,8.62) -- (7.52,8.84);
  \node[anchor=west, align=left, font=\tiny, text=acc2] at (8.58,8.56) {\textbf{Stepped A--Z Thumb Tab}\\0.525\,in clear of right trim\\(LSI \texttt{FCG-07} safe $\geq$0.50\,in)};
  \draw[-{Latex[length=1.6mm]}, acc2] (8.55,4.30) -- (7.25,4.30);
  \node[anchor=west, align=left, font=\tiny, text=acc2] at (8.58,4.30) {Margins: 0.76\,in inner,\\0.78\,in outer, 0.94\,in top/bot};
\end{tikzpicture}
\caption{Measured spatial geometry of the canonical 8$\times$10-inch two-column reference page (\texttt{templates/encyclopedia\_8x10\_2col.tex} v2.0). Widening the outer margin to 0.78\,in gives a 0.18\,in pure-ink stepped A--Z thumb tab 0.525\,in inside the trim edge while preserving a 3.10\,in column measure.}
\label{fig:grid}
\end{figure*}

To resolve every gap above inside a single canonical interior builder (preventing template fork sprawl), we registered \path{templates/encyclopedia_8x10_2col.tex} v2.0.0 in the factory's schema-validated \path{templates/registry.json}, driven by \path{scripts/fce/fce_print_edition.py} and \path{scripts/fce/encyclopedia_layout.py}. Figure~\ref{fig:grid} illustrates the measured spatial anatomy of the 8$\times$10-inch page, and Table~\ref{tab:primitives} maps all six v2.0 primitives to their external lineage and POD safety envelopes.

\begin{table*}[t]
\centering
\caption{The six canonical v2.0 primitives implemented in \texttt{templates/encyclopedia\_8x10\_2col.tex}, plus Diderot frontispiece and commissioned 330-DPI engraving plate frames.}
\label{tab:primitives}
\footnotesize
\renewcommand{\arraystretch}{1.18}
\begin{tabularx}{\textwidth}{@{} >{\bfseries}p{0.55cm} >{\raggedright\arraybackslash\bfseries}p{2.95cm} L L @{}}
\toprule
\# & v2.0 Primitive & TeX / TikZ Implementation & New Content Types Unlocked \\
\midrule
1 & Dual Serif + Sans + Mono Typography & \texttt{TeX Gyre Pagella} prose + \texttt{IBM Plex Sans} (\texttt{Numbers=\{Lining,Monospaced\}}, \texttt{Ligatures=NoCommon}) + \texttt{IBM Plex Mono} & Separates narrative prose from structured data, code tokens, telemetry labels, and KPI numerals \\
2 & Stepped A--Z Thumb Tabs & Recto TikZ overlay (\texttt{\textbackslash encthumboverlay}) stepping $y = 1.04 + 0.295k$\,in ($k\in[0,25]$) at $0.525$\,in from trim; cleared before back matter & Instant physical riffle navigation across 300--600\,pp POD volumes at \$0 extra manufacturing cost \\
3 & Generalized 4-Axis Telemetry Bar & \texttt{\textbackslash encgauge\{L1\}\{v1\}\{L2\}\{v2\}}\linebreak\texttt{\{L3\}\{v3\}\{TAG\}\{VAL\}} (with \texttt{\textbackslash evbar} shorthand for policy/intel) & Domain-agnostic uncertainty glyphs: Policy (\textsc{prov/corr/verif/disp}), Science (\textsc{evid/repl/cons/risk}), Wargames (\textsc{runs/sens/robust/var}) \\
4 & Felton KPI Strip + Tufte Sparklines & Full-width \texttt{databox} with horizontal \texttt{tabularx} tabular KPIs + normalized vector \texttt{\textbackslash encspark} trendlines & Quantitative datasets, cost-exchange ratios, simulation outcomes, and corpus growth curves \\
5 & Dialectical Split-Column Box & Breakable 2-col \texttt{dialecticbox} with vertical center hairline and sans sub-headers & Contested claims (\emph{Claim of Record} vs.\ \emph{Audited Record}), strategic debates, oral-history/bilingual splits \\
6 & Taxonomy Ribbons + Living-Graph Colophon & \texttt{\textbackslash encmeta\{DOMAIN\}\{ERA\}\{CUTOFF\}} under major headwords + neoclassical \texttt{\textbackslash enccolophon} with \texttt{llms.txt} URI & Grounds fast-moving domains in explicit cutoffs while bridging finite print to living digital graphs \\
\bottomrule
\end{tabularx}
\end{table*}

\subsection{Emergent Imprint Persona: \emph{Index \& Plate}}

Rather than obscuring algorithmic compilation behind an anonymous corporate masthead, we designed a dedicated reference imprint under Nimble Books LLC that makes its compilation machinery an explicit trust contract. Following mandatory duplicate-check and live external trademark screening (which eliminated \emph{Renvoi Press}, \emph{Syntagma Press}, \emph{Terminus Press}, \emph{Quarto \& Plate}, \emph{Al Fihrist Editions}, \emph{Orbis Books}, \emph{Nabu Press}, and \emph{Periplus}), we registered \textbf{\emph{Index \& Plate}} (\texttt{index\_and\_plate}) via \texttt{EnhancedImprintCreator}, pairing Diderot's two structural pillars: verifiable \emph{index} (taxonomy, \emph{renvoi}, telemetry) and engraved visual \emph{plate}.

Under publisher policy requiring every model persona to carry an explicit \texttt{AI} proper-name suffix (distinguishing machine roles from human publisher Fred Zimmerman), \emph{Index \& Plate} defines three specialized personas registered in \path{shared/personas/data/personas.json}:
\begin{itemize}
\item \textbf{Renvoi AI} (\emph{Chief Encyclopedist}): Named for Diderot's 1751 cross-reference discipline; directs A--Z architecture, verified \emph{See also} trails, and dryly analytical \emph{Compiler's Angle} callouts ($\sim$20\% of entries).
\item \textbf{Ledger AI} (\emph{Evidentiary Auditor}): Enforces strict separation between \emph{claims of record} and \emph{claims of occurrence}, hard cutoff dates, and deterministic 4-axis Telemetry Bar scoring.
\item \textbf{Planche AI} (\emph{Visual \& Plate Architect}): Directs the \emph{Syst\`eme Figur\'e} frontispiece, 330+~DPI monochrome copperplate engravings (zero AI-rendered text inside artwork), sparklines, and infodense reference cards.
\end{itemize}

\section{Empirical Case Study: \emph{Index \& Plate} Volume~I}
\label{sec:casestudy}

We evaluated the complete architecture on Inaugural Volume~I: \emph{Encyclopedia of Algorithmic Warfare: Autonomy, Targeting, and Command in the Age of Machine-Speed War} (ISBN~9798259521575, evidentiary cutoff December~31, 2025). The upstream source was an audited 13-chapter monograph (215k words) originally planned as a linear handbook.

\subsection{Rebalancing from Barbell to Browsable Encyclopedia}

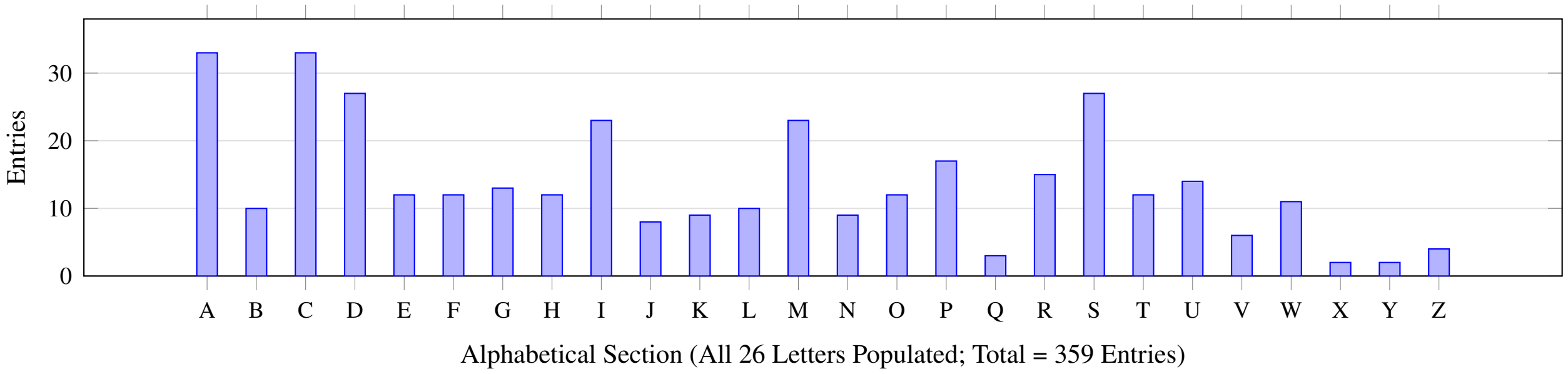
\begin{figure*}[t]
\centering
\begin{tikzpicture}
\begin{axis}[
  ybar,
  width=0.96\textwidth,
  height=4.3cm,
  bar width=6.2pt,
  ylabel={Entries},
  xlabel={Alphabetical Section (All 26 Letters Populated; Total = 359 Entries)},
  symbolic x coords={A,B,C,D,E,F,G,H,I,J,K,L,M,N,O,P,Q,R,S,T,U,V,W,X,Y,Z},
  xtick=data,
  ymin=0, ymax=38,
  tick label style={font=\scriptsize},
  label style={font=\footnotesize},
  ymajorgrids=true,
  grid style={black!12},
  every axis plot/.append style={fill=acc2!72, draw=black!75}
]
\addplot coordinates {
  (A,33)(B,10)(C,33)(D,27)(E,12)(F,12)(G,13)(H,12)(I,23)(J,8)(K,9)(L,10)(M,23)
  (N,9)(O,12)(P,17)(Q,3)(R,15)(S,27)(T,12)(U,14)(V,6)(W,11)(X,2)(Y,2)(Z,4)
};
\end{axis}
\end{tikzpicture}
\caption{Alphabetical entry distribution of \emph{Encyclopedia of Algorithmic Warfare} (359 A--Z entries across all 26 letters, median 302 words, IQR 46--992 words, max 4,317 words; zero empty letters and zero 5,000+-word dumps).}
\label{fig:dist}
\end{figure*}

An initial A--Z decomposition produced 136 entries with a severe barbell skew: 86.3\% of prose sat inside 35 long chapter-length essays (exceeding 5,000 words) while letter \texttt{V} contained zero entries. Re-architecting the corpus into \textbf{359 A--Z entries} across all 26 letters (\texttt{A:33} through \texttt{Z:4}, \texttt{V:6}; 237,718 words total) eliminated every 5,000+-word monolith, capped the 8 flagship Pillar monographs at 4,317 words, placed 91.2\% of prose in the prime 250--2,999-word browsable tier, expanded lightly shaded Jane's-style System Specification Grids to all 32 fielded/announced systems (each carrying a deterministic 4-axis Telemetry Bar), and added 74 signed \emph{Compiler's Angle} picks (20.6\%), 11 monochrome vector infodense cards, 4 Felton KPI + Tufte sparkline strips, 3 Dialectical Split Boxes, a full-page Diderot \emph{Syst\`eme Figur\'e} frontispiece, and 12 commissioned pure-grayscale copperplate-engraving plates (Plates~I--XII). Figure~\ref{fig:dist} plots the resulting A--Z alphabetical coverage across all 26 letters and reports entry-length summary statistics in its caption.

\subsection{Cross-Iteration Print and Economic Measurements}

Table~\ref{tab:evolution} compares our three complete validated builds from run artifacts. Switching from 7$\times$10 to canonical 8$\times$10 (\texttt{POD: B\&W 8 x 10 in or 254 x 203mm Perfect Bound on White w/Matte Lam}) cut 36 pages on v1 even after adding the full-page Diderot frontispiece and 12 full-width plates---reducing retail list price by \$2.00 (\$38.99 $\to$ \$36.99) under the publisher's \$7.50 net-revenue floor at 40\% wholesale discount. Adding all six v2.0 primitives (including 0.78\,in outer margins for stepped A--Z thumb tabs, 4 KPI/sparkline strips, 3 Dialectical Split Boxes, and unbreakable \emph{Compiler's Angle} boxes) yielded a 492-page volume at \$37.99---still \$1.00 cheaper and 22 pages thinner than the unillustrated 7$\times$10 edition.

\begin{table*}[t]
\centering
\caption{Measured evolution across three validated production builds of \emph{Encyclopedia of Algorithmic Warfare} (ISBN~9798259521575). All runs incurred \$0.00 paid external API spend.}
\label{tab:evolution}
\footnotesize
\renewcommand{\arraystretch}{1.16}
\begin{tabularx}{\textwidth}{@{} >{\raggedright\arraybackslash\bfseries}p{3.45cm} L L L @{}}
\toprule
Metric & 7$\times$10 v1 (Nimble Books) & 8$\times$10 v1 (Canonical Reg.) & \textbf{8$\times$10 v2.0 (Index \& Plate)} \\
\midrule
Trim / Extent & 7.0$\times$10.0\,in $\cdot$ 514\,pp & 8.0$\times$10.0\,in $\cdot$ 478\,pp & \textbf{8.0$\times$10.0\,in $\cdot$ 492\,pp} \\
Cover Wrap / Spine & 15.291$\times$10.250\,in & 17.212$\times$10.250\,in (0.962\,in) & \textbf{17.239$\times$10.250\,in (0.989\,in)} \\
US List (40\% disc.) & \$38.99 & \$36.99 & \textbf{\$37.99} (UK \pounds30.39, EU \texteuro35.33) \\
Embedded OpenType & 5 (Pagella + LMMono) & 5 (Pagella + LMMono) & \textbf{10 (Pagella + IBM Plex Sans/Mono)} \\
Type~1 Fonts & 0 & 0 & \textbf{0} \\
Commissioned Plates & 0 & 12 (330.2\,DPI, \texttt{DeviceGray}) & \textbf{12 (336.5\,DPI, \texttt{DeviceGray})} \\
v2.0 Benchmark Primitives & Icons + 11 cards + 32 boxes & + Diderot + \texttt{\textbackslash evbar} + Jane's grids & \textbf{All 6 v2.0 primitives + A--Z thumb tabs} \\
Tightest Margin (\texttt{FCG-07}) & $\geq$0.50\,in & 0.554\,in (0 violations) & \textbf{0.55\,in (incl.\ 26 thumb tabs; 0 viol.)} \\
LSI Checks / Blockers & 0 blockers & 0 blockers & \textbf{128 PASS / 0 blockers (361/361 bkmks)} \\
Independent \texttt{HOL-01} & PASS & PASS & \textbf{PASS} (0 critical, 0 major findings) \\
\bottomrule
\end{tabularx}
\end{table*}

\section{Failure Modes Caught by Deterministic and Holistic Gates}
\label{sec:failures}

In keeping with SONM's empirical reporting standard, Table~\ref{tab:failures} records all eight genuine build defects caught across automated preflight, visual smoke inspection, LSI validation, and independent Codex-CLI holistic review (\texttt{HOL-01}) during Volume~I construction. Every defect was fixed at the canonical template or pipeline source rather than patched in a built PDF.

\begin{table*}[t]
\centering
\caption{Eight real production defects caught across smoke inspection, LSI validation, and independent holistic review during Volume~I construction, and their root-cause fixes.}
\label{tab:failures}
\footnotesize
\renewcommand{\arraystretch}{1.16}
\begin{tabularx}{\textwidth}{@{} >{\bfseries}p{0.55cm} >{\raggedright\arraybackslash\bfseries}p{2.75cm} L L @{}}
\toprule
\# & Gate / Catch & Observed Failure & Canonical Source Fix \\
\midrule
1 & \texttt{INT-12} (v1) & \texttt{\textbackslash texorpdfstring} injected \texttt{[Legal]} text into PDF bookmarks, breaking heading match & Replaced PDF-string fallback with empty \texttt{\{\}} across all 5 TikZ icons \\
2 & Smoke margin audit & Bare domain \texttt{map.ukrdailyupdate.com} protruded to 0.059\,in from right trim & Extended \texttt{wrap\_breakable\_urls()} to wrap bare TLD domains in \texttt{\textbackslash nolinkurl} \\
3 & LuaLaTeX compile & \texttt{\textbackslash hiderowcolors} emitted \texttt{\textbackslash noalign} outside \texttt{longtable}, halting page 10 & Replaced with \texttt{\textbackslash rowcolors\{2\}\{\}\{\}} after \texttt{\textbackslash end\{longtable\}} \\
4 & \texttt{INT-18} (Art.~50) & Adding 12-plate disclosure pushed ``production'' 187\,chars past ``AI'' (window 180) & Rewrote sentence placing ``AI-assisted'' and ``generating'' within 30\,chars \\
5 & \texttt{INT-12} (v2.0) & \texttt{IBM Plex Sans} \texttt{fi}/\texttt{fl} ligatures re-encoded as \texttt{\~A} after PDF/X-1a on 11 headings & Added \texttt{Ligatures=NoCommon} to \texttt{\textbackslash setsansfont} and \texttt{\textbackslash setmonofont} \\
6 & Visual smoke check & \texttt{\textbackslash\textbackslash} inside \texttt{tabularx} stacked 4 Felton KPIs vertically instead of horizontally & Replaced cell line breaks with \texttt{\textbackslash par\textbackslash vspace\{1.5pt\}} in \texttt{\_render\_databox\_tex} \\
7 & \texttt{HOL-01} (pass~1) & Pandoc \texttt{\textbackslash label\{...\}} broke regex binding headwords to following \texttt{systembox} (e.g., \emph{Shahed-136}); duplicate address on p.~2 & Made Step~7 regex skip optional \texttt{\textbackslash label} with \texttt{\textbackslash needspace\{2.5in\}}; deduplicated copyright notes \\
8 & \texttt{HOL-01} (pass~2) & Short \texttt{anglebox} orphaned its Renvoi~AI signature onto p.~32; \texttt{house\_standard} cited pre-\texttt{Scale}/pre-\texttt{linespread} points & Set \texttt{breakable=false} on \texttt{anglebox}; aligned \texttt{house\_standard} with rendered spec \\
\bottomrule
\end{tabularx}
\end{table*}

Two lessons stand out for Singularity-era publishing pipelines. First, \textbf{font-level PDF/X-1a extraction testing is non-negotiable}: visually spotless OpenType ligatures (\texttt{fi}, \texttt{fl}) silently corrupt machine search and bookmark verification after Ghostscript conversion unless \texttt{Ligatures=NoCommon} is enforced on \emph{every} font family, not just the body serif. Second, \textbf{independent cross-model holistic review catches layout-to-specification drift that deterministic rules miss}---such as an orphaned 1-line box signature on page~32 or an exact 0.89$\times$ font scaling discrepancy measured directly from PDF glyph streams.

\section{Limitations, Epistemic Risks, and AI Disclosure}
\label{sec:limitations}

This work has five clear limitations that bound its claims:
\begin{enumerate}
\item \textbf{Single-volume empirical validation ($N=1$):} While \path{encyclopedia_8x10_2col.tex} v2.0 defines domain-agnostic telemetry (\texttt{\textbackslash encgauge}), sparklines, and dialectical blocks, full-scale production has been verified on one 492-page defense-policy volume. Generalization to simulation compendia, polyphonic oral histories, and quantitative datasets remains to be tested in subsequent \emph{Index \& Plate} volumes.
\item \textbf{Monochrome POD physical ceiling:} Uncoated 50-lb white POD stock precludes coated photographic blacks, multi-color semantic channels, and physical die-cut thumb tabs. Our pure-ink stepped thumb tabs and 336.5-DPI copperplate engravings are disciplined workarounds, not exact equivalents to offset museum editions.
\item \textbf{Cutoff decay under machine-speed change:} Freezing a December~31, 2025 cutoff is a feature for epistemic auditability, not a cure for real-world obsolescence. The back-matter Living-Graph colophon (\texttt{llms.txt}) mitigates decay only if the publisher maintains the companion web surface.
\item \textbf{Scope of \texttt{HOL-01} verification:} Automated and holistic production gates verify typography, layout integrity, bookmark alignment, metadata agreement, and placeholder absence; they do not substitute for independent domain-expert verification of every underlying historical or technical citation.
\item \textbf{No physical proof or barcode scan yet:} Volume~I is validated locally and held pending publisher visual inspection; physical proof-copy inspection and optical barcode scanning occur downstream of print-partner submission.
\end{enumerate}

\balance
\paragraph{AI-Use Disclosure.}
In accordance with arXiv's policy on generative-AI tools and authorship, Fred Zimmerman is the sole author of this paper and assumes full legal, scholarly, and factual responsibility for all contents, claims, citations, and empirical measurements (editorial ``we'' is used conventionally throughout). No AI system or editorial persona is listed as an author. Large language model and automation tools (subscription CLI workflows organized operationally under the imprint personas \emph{Renvoi AI}, \emph{Ledger AI}, and \emph{Planche AI}) were used as assistance tools for external benchmark retrieval, \LaTeX{} macro engineering, build automation, and manuscript drafting and editing under the author's direction and final review. All empirical measurements, page counts, character measures, DPI values, validation outcomes, and failure logs were computed directly from local build and validation artifacts rather than fabricated. Paid external API spend was \$0.00.

\section{Conclusion}
\label{sec:conclusion}

The human urge to encyclopedize---from Sumerian clay lexical tablets through Diderot's \emph{Planches} and \emph{renvois} to Asimov's fictional \emph{Encyclopedia Galactica}---was never merely a stopgap waiting for fast search. It is an enduring cognitive and cultural mechanism for drawing a finite, inspectable circle around an unbounded world. Under the accelerating knowledge velocity of the Singularity, neural models solve raw compression while intensifying the need for boundedness, explicit cutoffs, evidentiary telemetry, and tactile architecture. By uniting six modern benchmark design primitives inside a single canonical 8$\times$10 monochrome POD engine and giving algorithmic compilation an honest, disciplined imprint persona (\emph{Index \& Plate}), we show that one small publisher can produce locally validated, print-ready encyclopedias at trade prices---turning machine speed back into human legibility, while reserving final physical-quality judgment for proof-copy inspection.

{\small
\bibliographystyle{plainnat}
\bibliography{references}
}

\end{document}